# Radiation Hardness Study of 3 nm FinFET and Gate-All-Around FET (GAA-FET) SRAMs

Albert Lu, Reza Arghavani, and Hiu Yung Wong

***Abstract —*** **The ’3 nm’ node is a technology node where both FinFET and Gate-All-Around FET (GAA-FET) may be used. In this paper, the radiation hardness of 3 nm FinFET and GAA-FET static random access memory (SRAMs) is studied and compared using 3D Technology Computer-Aided Design (TCAD) simulations in a full cell domain. Two types of 3 nm GAA-FET SRAMs and one type of 3 nm FinFET SRAM are studied. One of them is a GAA-FET, named “GAA”, which uses anti-punchthrough doping as the substrate isolation. Another one is a GAA-FET, named “GAA-BDI”, which uses a bottom dielectric isolation (BDI) as its substrate isolation. The FinFET device uses anti-punchthrough doping. To fairly compare their radiation hardness, all three SRAMs are calibrated so that their current-voltage (I-V) characteristics and static noise margins (SNMs) match well. The SRAMs are then initialized into one of the worst-case scenarios, and radiation strikes are performed at some of the most vulnerable locations. The “GAA-BDI” SRAM was found to be more radiation-hard than the “GAA” and FinFET SRAMs due to the BDI. The radiation hardness of the “GAA” and FinFET SRAMs strongly depend on the striking locations. Surprisingly, it is found that the radiation hardness of the “GAA” is worse than FinFET SRAMs for substrate strikes. Through systematic simulations, this can be explained by the difference in the substrate-to-channel resistance. To increase the radiation hardness, one may reduce the substrate thickness between the shallow-trench isolation (STI). Moreover, ”GAA” is also worse when the striking is perpendicular to the channel due to the wider GAA sheet width than the fin width.**

## I. Introduction

ELECTRONICS are increasingly placed in a variety of environments with varying levels of radiation. In order for them to be used effectively, reliability is important. Radiation can affect reliability, so radiation hardness has been an important metric to consider ever since it was discovered that it could affect electronic devices. More specifically, cosmic rays and alpha particles are the main sources of radiation that have been known to affect these devices [1]–[3]. The devices themselves can consist of memory, transistors, and other components. In this work, memory will be the main focus.

Albert Lu and Hiu Yung Wong are with the Electrical Engineering Department, San Jose State University, San Jose, CA, USA (E-mail:hiuyung.wong@sjsu.edu). Reza Arghavani is with Sandia National Laboratories, Albuquerque, NM, USA.

In order to make memories denser, reduce power consumption, and increase performance, transistor scaling has continued. Moore’s Law, which states that transistor density would double almost every two years, has been a major observation of the progress [4] [5]. However, in order to continue scaling transistors, it was necessary to adopt new transistor architectures. The issues with scaling transistors were mainly due to short channel effects, increased leakage, and variability. Short channel effects were caused by the reduction of the gate length, which led to the gate losing more control to the drain instead. Various leakages, such as subthreshold leakage, band-to-band tunneling, and gate leakage, caused additional scaling problems. Variability in the doping concentration, work function, and more also caused problems. The variability that used to be small relative to a large device would be much more impactful for a smaller device and thus could not be averaged out well anymore. As a result, the industry has gone from planar transistors to Fin Field-Effect-Transistors (FinFET) and now to Gate-All-Around Field-Effect-Transistors (GAA-FET). This change in architecture has allowed for transistor scaling to continue while mitigating the short channel effects, leakage, and variability issues. Process node names are given as transistors scale to indicate progress. The “3 nm” node is one of the latest. It is also one of the nodes where both FinFET and GAA-FET might be used. As transistors scale and memories become denser, they become more susceptible to radiation because the charge stored to represent a bit often decreases [6]. Radiation hardness on the most recent nodes has not been fully studied.

There have already been some works discussing the radiation hardness of FinFET and GAA-FET. In [7], a 3 nm FinFET is discussed, but the dimensions are not clearly stated. This makes it hard to compare to other nodes and transistor architectures, like GAA-FET. SRAMs are also not discussed. In [8], the single event transients of FinFET and nanosheets (GAA-FETs) are discussed. The paper concludes that nanosheets are more radiation-hard than FinFETs in their study. However, this paper is based on the 11 nm and 6 nm process nodes. It is unsure if those findings will be applicable to newer process nodes, such as 3 nm. Furthermore, this paper does not study SRAMs, which can be much more different than just a single transistor. To study the radiation effect of an SRAM, it is important to perform a full domain simulation to capture the layout effects [9]. In [10], radiation effects on several novel devices, such as nanosheets, forksheets, and complementary FETs, are investigated. They discuss using a 3 nm process node. However, there is only discussion on an SRAM latch

TABLE I
3 NM NODE DIMENSIONS FOR FINFET AND GAA-FET.

| Parameter | GAA | GAA-BDI | FinFET |
|---|---|---|---|
| Channel Doping | No | No | No |
| Substrate Isolation | $10^{18}$ $cm^{-3}$ | BDI | $10^{18}$ $cm^{-3}$ |
| Inner Spacer | 6 nm | 6 nm | N/A |
| Oxide Thickness ($t_{ox}$) | 0.56 nm | 0.56 nm | 0.56 nm |
| $HfO_2$ Thickness ($t_{hk}$) | 2 nm | 2 nm | 2 nm |
| Oxide Dielectric Constant | 3.5 | 3.5 | 3.5 |
| $HfO_2$ Dielectric Constant | 20 | 20 | 20 |
| Number of Sheets | 3 | 3 | N/A |
| Silicon Sheet Thickness ($t_{si}$) | 6 nm | 6 nm | N/A |
| Sheet-to-Sheet Spacing ($t_{sus}$) | 10 nm | 10 nm | N/A |
| Total Height | 48 nm | 48 nm | 50 nm |
| Gate Length (Gate Metal) ($L_G$) | 12.8 nm | 12.8 nm | N/A |
| Gate Length (Gate Metal + $2t_{hk}$) ($L_{G1}$) | 16.8 nm | 16.8 nm | *18nm |
| Sheet/Fin Width (NMOS) | 13 nm | 13 nm | 6 nm |
| Sheet/Fin Width (PMOS) | 17 nm | 17 nm | 6 nm |
| N-Type Work function | 4.346 eV | 4.346 eV | 4.358 eV |
| P-Type Work function | 4.914 eV | 4.914 eV | 4.884 eV |
| S/D Doping Outside of Inner Spacer | Yes | Yes | N/A |

*For the gate length of the FinFET device, it is the length in the source/drain direction of the $HfO_2$ layer around the gate.

and not the full SRAM design. This does not allow coverage of some sensitive cases, such as when the SRAM is in a hold state and a neighboring cell is being written. In our previous works [11][12], the radiation hardness of FinFETs and nanowire SRAMs are discussed. There is also a discussion of key striking locations on a full 6T-SRAM bit cell as well as consideration of radiation on layout effects. However, the work was limited to a technology corresponding to a 5 nm node (e.g., long channel length and no inner spacer for GAA-FET). It did not consider the effect of BDI and strikes that hit PFET and NFET at the same time. It also did not consider the effect of substrate strikes. In [13] and [14], different types of GAA-FETs and their radiation hardness are also discussed. But it was only a comparison between GAA with and without BDI. Moreover, their voltage-transfer-characteristic curves (VTCs) are not symmetric.

Therefore, in this paper, we perform a more systematic study on the radiation hardness of “3 nm” node transistors (FinFET, GAA with and without BDI), with well-designed VTCs and transistors’ on-off current, to elucidate the benefits and drawbacks of using advanced technologies in terms of radiation hardness.

## II. STRUCTURE DIMENSIONS

This work will analyze transistors of the “3 nm” process node. Nowadays, process node names (such as “5 nm”, “3 nm”) are mostly just a name to indicate the next iteration in transistor architectures. Foundries and other companies can have different dimensions for the same process node name. Specific details of the transistor dimensions and process flow are often not revealed and are highly confidential. Therefore, in order to still be relevant to what is used in the industry, the 2024 IRDS roadmap “More Moore” [15] is used as a guide on the dimensions for 3 nm. The report also specifies the transistor architecture projected to be used (e.g. FinFET or GAA-FET). In the 2024 edition, the report refers to the dimensions for a 3 nm FinFET, but not a 3 nm GAA-FET. The 3 nm GAA-FET node dimensions are based on [16] instead.

In order for a fair comparison, the GAA-FET and FinFET must have their electrical characteristics calibrated to be similar. Thus, the dimensions used for the 3 nm GAA-FET will be chosen to match close to [16] but will be adjusted with consideration to the 3 nm FinFET dimensions. Some dimensions for the 3 nm FinFET are also adjusted to aid in calibration. As part of the calibration, the $I_{OFF}$ and equivalent oxide capacitance values from IRDS 2024 More Moore are also matched. The equivalent oxide capacitance specified from IRDS was about 34.52 fC/$\mu$m. Thus, the oxide thickness was adjusted to 0.56 nm and the $HfO_2$ thickness to 2 nm to approximately match this. The gate metal WF for both n-type and p-type devices was also adjusted to match the $I_{OFF}$ and keep the IV curves as similar and symmetric as possible. After repeated calibration using device simulation, the dimensions for the 3 nm node are shown in Table I.

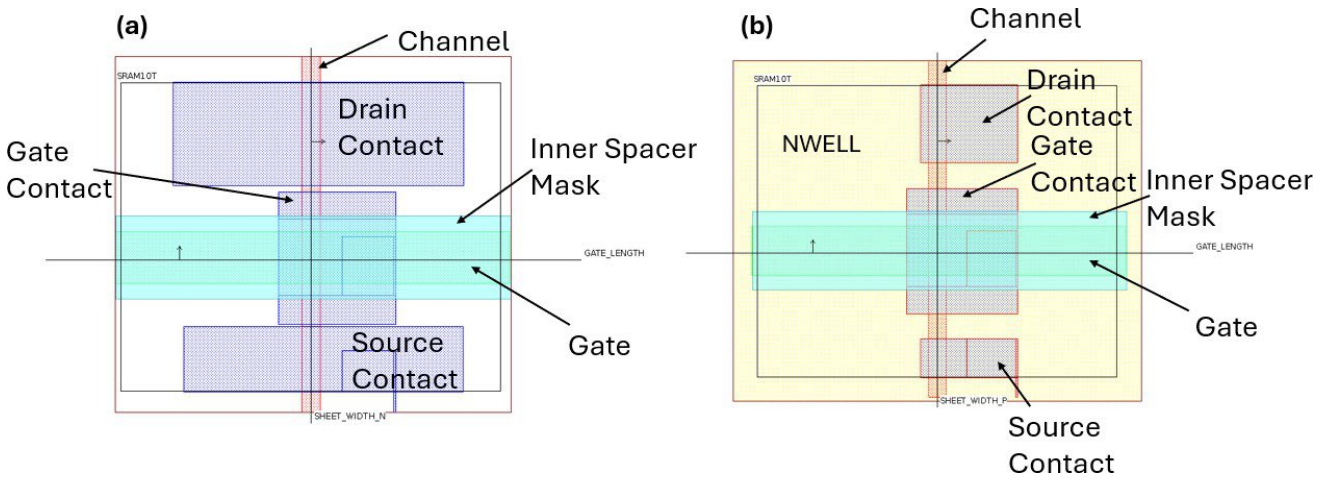

Fig. 1. Layout of individual n-type (a) and p-type (b) transistors.

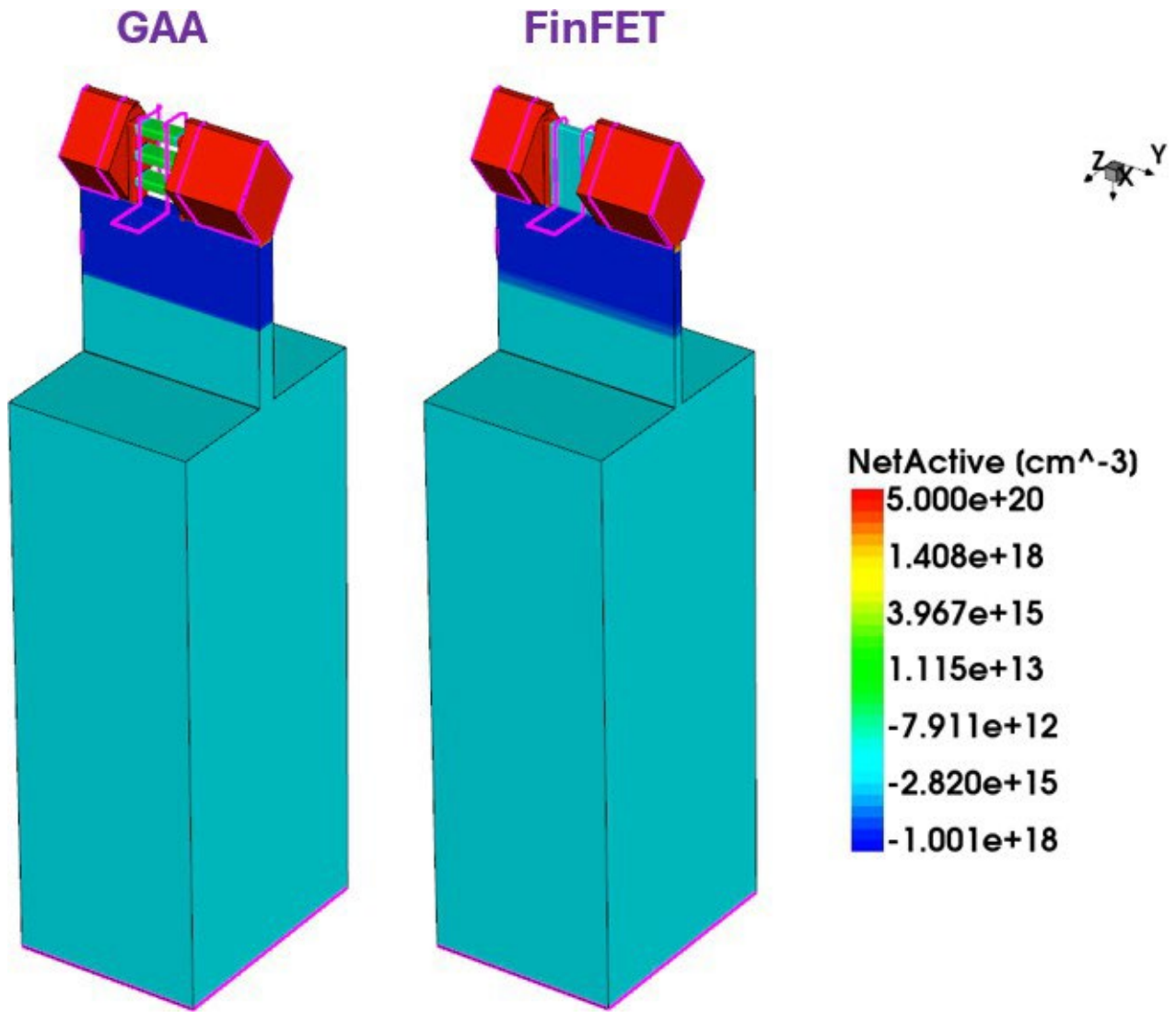

Fig. 2. GAA and FinFET 3D structure view. Oxide, $HfO_2$, and nitride layers are not shown for clarity. GAA-BDI is not shown.

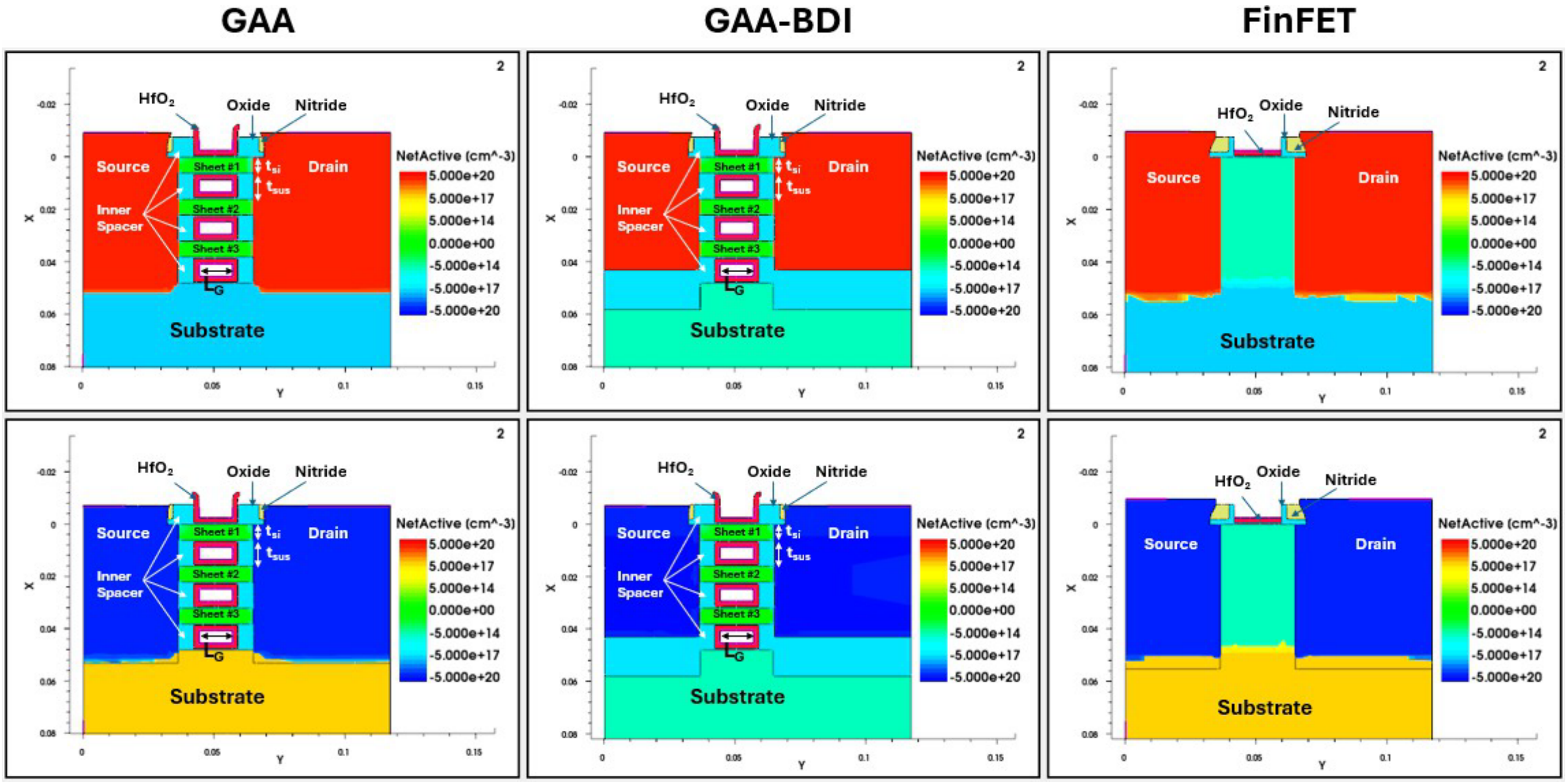

Fig. 3. GAA, GAA-BDI, and FinFET cross sections cut along the source/drain.

Table I shows that the three types of devices to be studied are called “GAA”, “GAA-BDI”, and “FinFET”. The GAA and the GAA-BDI are mostly similar except that the GAA-BDI uses a bottom dielectric isolation (BDI) for its substrate isolation. Substrate isolation means the method used to isolate the source and drain to prevent leakage. The BDI from [16] is used. It is a “partial BDI” [16]–[18] where only the region under the source and drain have oxide and the bottom of the sheets does not. If oxide is also placed underneath the sheets, then it would be a “full BDI” method like in [19]. “Substrate Isolation” in the table means either 50 nm of anti-punch-through doping or a partial bottom dielectric isolation (BDI) is used. All three devices have the n-type and p-type channel as Silicon. Some parameters for GAA-FET do not apply for FinFET, but some values are specified for the related terms. An example is the sheet width and fin width are related, so they are placed in the same row.

## III. SIMULATION SETUP

A simulation environment is then set up for testing radiation strikes against an 6T-SRAM bit cell. This would help to determine how the voltages change and thus whether the bit will flip or not. Sentaurus Process (SProcess) is used for process simulation, Sentaurus Device (SDevice) is used for device simulation, and Silicon Workbench is used to create the layout. A summary of the steps to create the simulation environment are listed as follows:

1) Create the layout for the individual transistors in Silicon Workbench.
2) Use SProcess to create the structure from the layout.
3) Use SDevice to simulate the IV characteristics.
4) Adjust dimensions to ensure fair comparison based on the IV.
5) Create the layout for the SRAM in Silicon Workbench using the final dimensions.
6) Use SProcess to create the SRAM from the layout.
7) Use SDevice to simulate the butterfly curves.
8) Ensure the butterfly curves are closely matching and have similar SNM. If not, perform NMOS and PMOS optimization of the dimensions. The final structures are shown in Table I.
9) Begin radiation hardness simulation for comparison.

In order to create a 6T-SRAM bit cell, the first step is to create the individual transistors that make it up. We need to create an n-type (NMOS) and p-type (PMOS) device. To make the transition to a full 6T-SRAM bit cell layout easier, the transistors will be created from a mask layout, which emulates a real process flow.

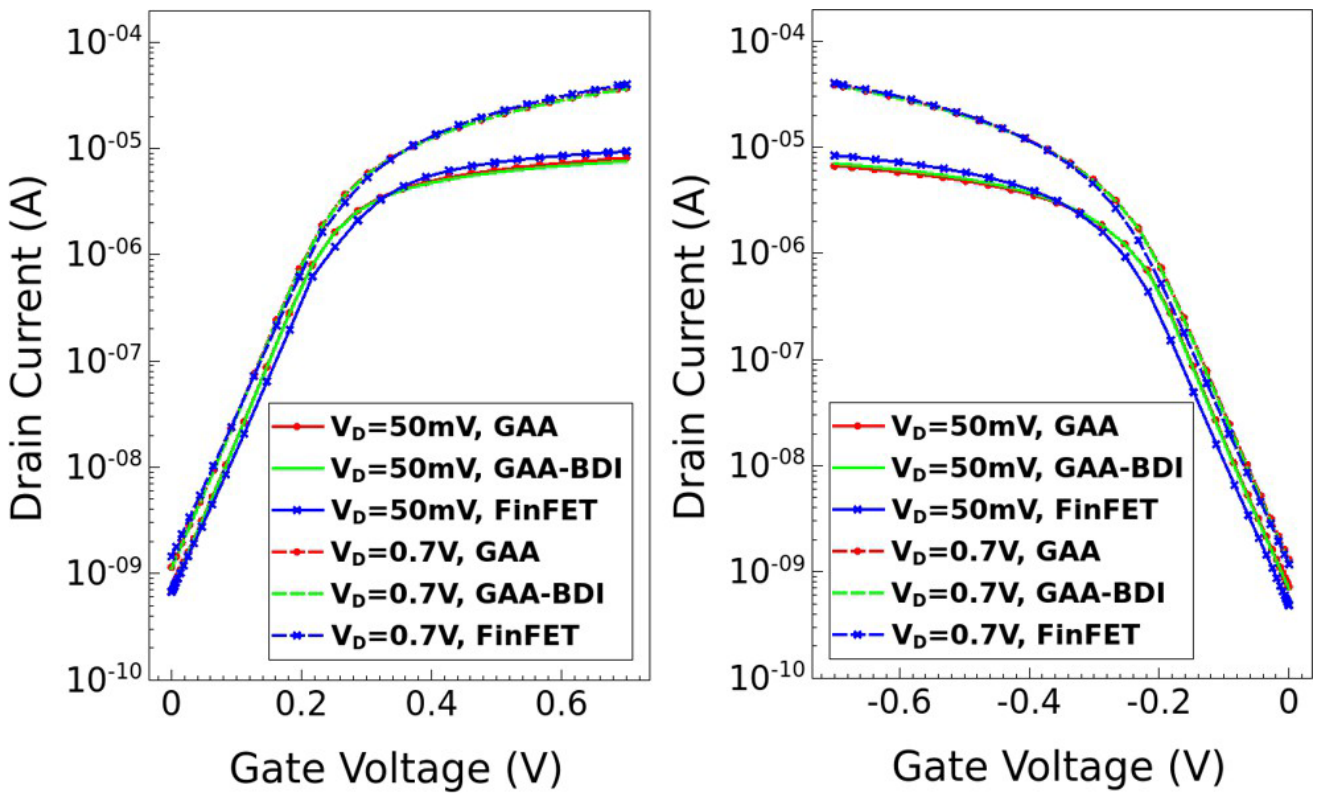

Fig. 4. Linear ($|V_D|$ = 50mV) and saturation ($|V_D|$ = 0.7V) $I_D$-$V_G$ curves for all structures to be compared. NMOS is on the left, and PMOS is on the right.

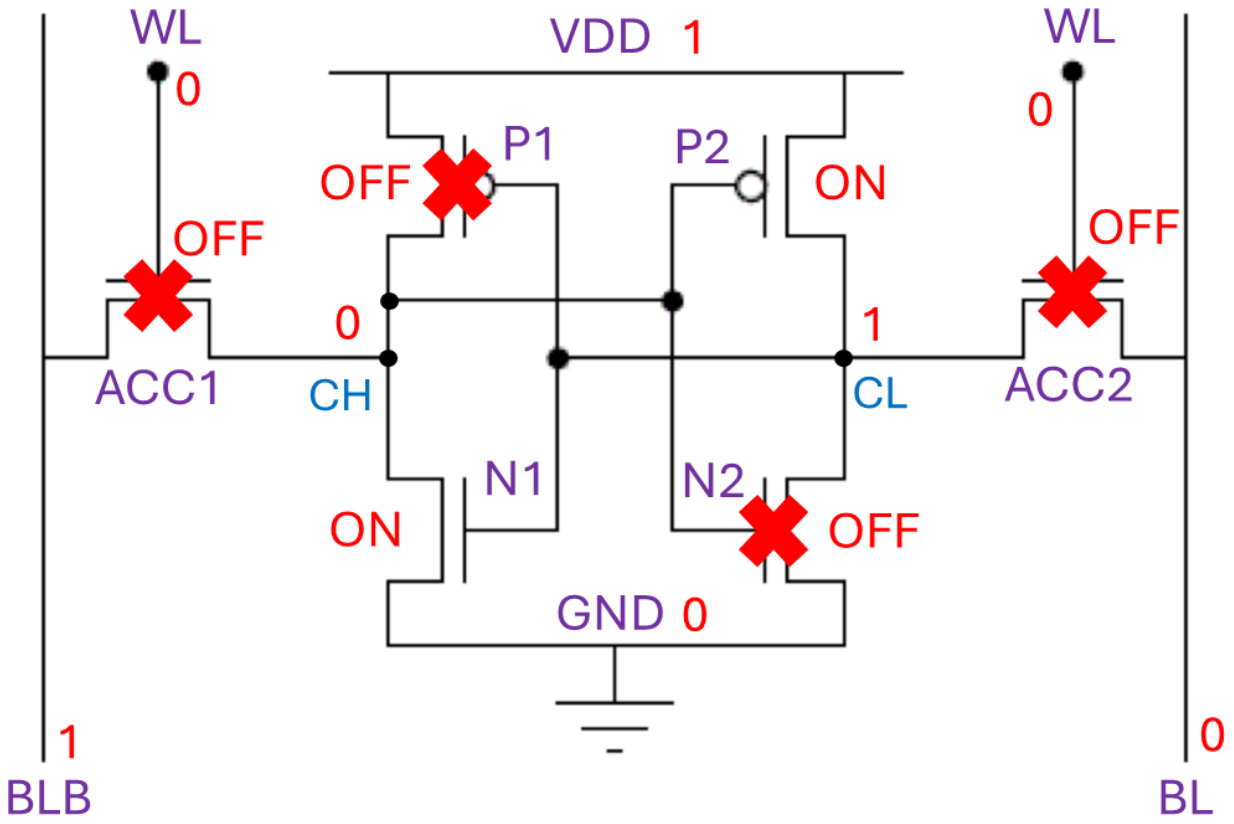

Fig. 5. SRAM Circuit Schematic. The red labels represent a specific initialization scenario.

A mask layout describes the layers that represent the gate, channel, and more. Silicon Workbench from the Synopsys TCAD environment will be used to create the layout. SProcess will then be used to build the actual transistor from the layout using a process simulation. It should be noted that the goal is not to create a transistor from a realistic process flow. In other words, it is not the goal to have accurate steps for doping, implantation, adding stress, etc. The goal of the layout approach is to help construct the transistors in a simple way. The layout approach will prove to be helpful for a full SRAM construction. The layouts of the individual NMOS and PMOS transistors are shown in Fig. 1.

SProcess is then used to create the structure from the layout. The 3D structure view of a GAA and FinFET is shown in Fig. 2, and the cross sections of the individual transistors are shown in Fig. 3. During the creation of the structure, GAA-FET and FinFET differ mainly in the way the channel is created. GAA-FET needs to form the sheets, and FinFET is simply just the fin. The source/drain epitaxial and doping were implemented through geometric commands.

SDevice is then used to create the $I_DV_G$ curves. Fermi-Dirac statistics are turned on. Doping dependent mobility, ballistic mobility, Philips Unified Mobility Model (PhuMob), high field saturation, effective intrinsic density, and Lombardi for surface scattering are enabled. The Piezo model is enabled to account for stress effects. The density gradient model is also used to account for quantum confinement effects. Traps are also activated at the $Si/SiO_2$ interface. Fig. 4 shows the final $I_DV_G$ curves for the structures. Both linear and saturation $I_DV_G$ curves are shown for both the NMOS and PMOS devices of the GAA, GAA-BDI, and FinFET devices. The $I_DV_G$ curves are considered matched because they are all close together.

After matching the $I_DV_G$ curves, the next step is to create the SRAM. Fig. 5 shows the SRAM circuit schematic that was used. It is a six transistor (6T) design where there are two cross coupled inverters and two access transistors. BL is the bit line and BLB is the bit line bar. WL is the word line used to control a read/write operation. N1 and N2 are pull-down transistors. P1 and P2 are pull-up transistors. Node CH and CL are where the SRAM bit values are stored. In order for the SRAM to work properly, the transistors must be made such that the pull-down transistors are stronger than the access transistors and the access transistors are stronger than the pull-up transistors. To accomplish this, the pull-down transistors use two fins. The access transistors in the layout have two fins, but one of the fins will be turned off such that only one fin is used. Fig. 6 shows the final SRAM structures to be used for the three types of devices. The full SRAM structure makes it clear that the layout must also be considered for radiation hardness studies because the placement of the transistors is important. For example, transistor N2 happens to be placed with transistor ACC2 such that a radiation strike could go through both in a straight line.

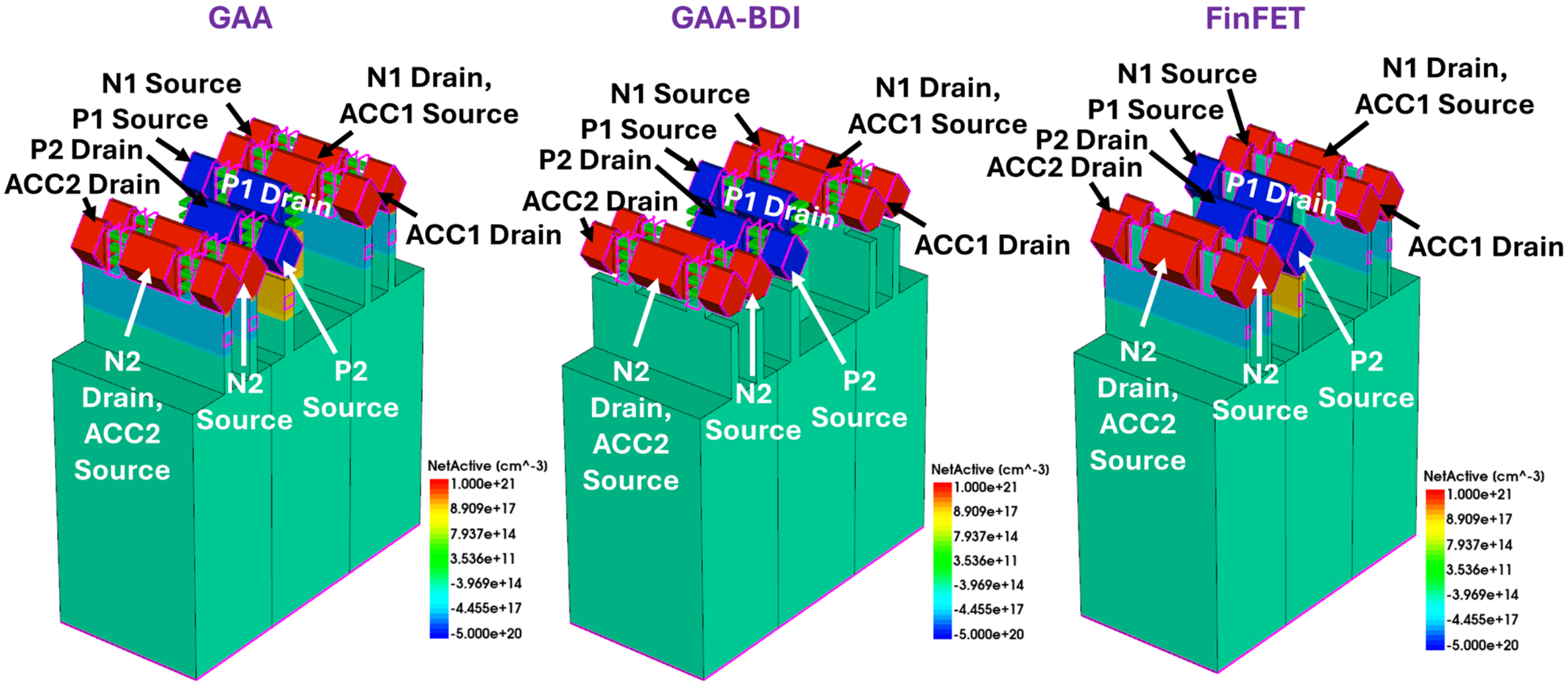

Fig. 6. SRAM structures. Oxide, Nitride, and HfO2 layers are not shown for clarity.

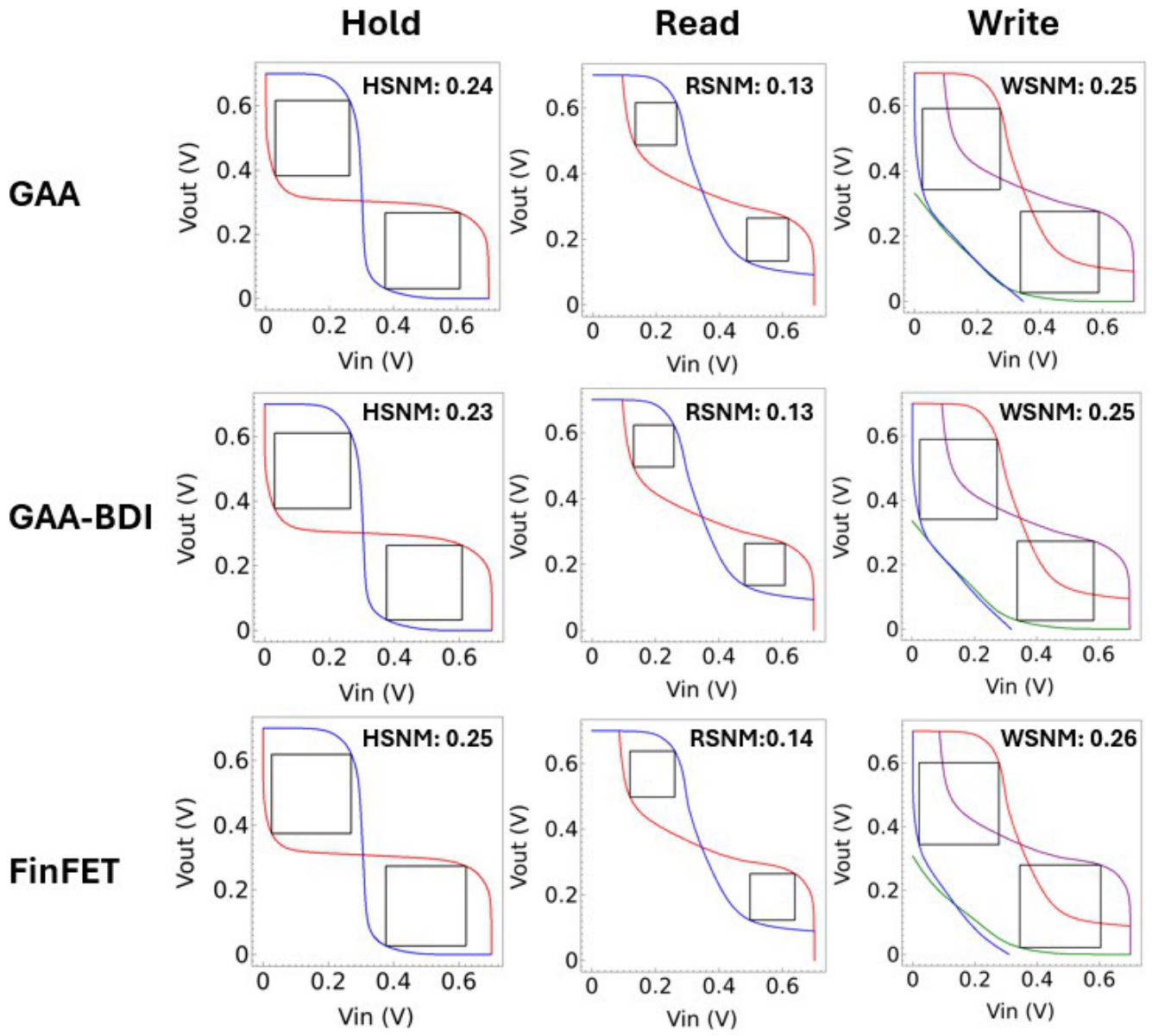

Fig. 7. GAA, GAA-BDI, and FinFET SRAM structure butterfly hold, read, and write curves. The Hold SNM (HSNM), Read SNM (RSNM), and Write SNM (WSNM) are also shown.

SDevice is then used to create the butterfly hold, read, and write curves and to extract the static noise margin (SNM) of each curve to identify the stability of the SRAM. Fig. 7 shows the butterfly hold, read, and write curves and their respective SNM values. The SNM of all the devices are almost identical, which makes them fair to compare with each other for radiation hardness.

## IV. RADIATION HARDNESS

The three devices to be compared are the GAA, GAA-BDI, and FinFET SRAMs. These devices have been designed such that the butterfly curves and SNM are all similar, which allows for a fair comparison.

In an SRAM, there are a few positions and conditions that are the most vulnerable to radiation strikes. The positions and conditions from [12] are used. In TCAD, a radiation strike can be defined by the time, position, direction, and intensity. The time is defined as a Gaussian distribution with a peak value of 50 ps and a standard deviation of 2 ps. The spatial variation of the strike is also a Gaussian distribution with the linear energy transfer (LET) in pC/µm used as the peak intensity. Linear energy transfer is the energy deposited per unit distance traveled. For each strike position and direction, the LET value will be varied to determine when the SRAM bit cell flips.

The SRAM is first initialized into the worst-case condition defined in [12] and shown as the red labels in the circuit schematic of Fig. 5. The red labels indicate which transistors are off and the voltages that are used at different circuit nodes. This represents the SRAM being initialized into a hold state and another cell in the same column being written. In this state, one of the worst-case scenarios is a strike that goes through the pull-down transistor N2 and the access transistor ACC2. A strike through both can cause both to turn on momentarily. N2 and ACC2 are both connected to ground in this situation. Thus, node CL would discharge to ground faster with this type of initialization setup. This scenario highlights why the layout is also important to consider for radiation hardness and that just a circuit schematic is not enough.

It was also found that the simulation mesh along the path that the radiation strike travels may need to be as dense as 1 nm to 2 nm between grid points for accurate results.

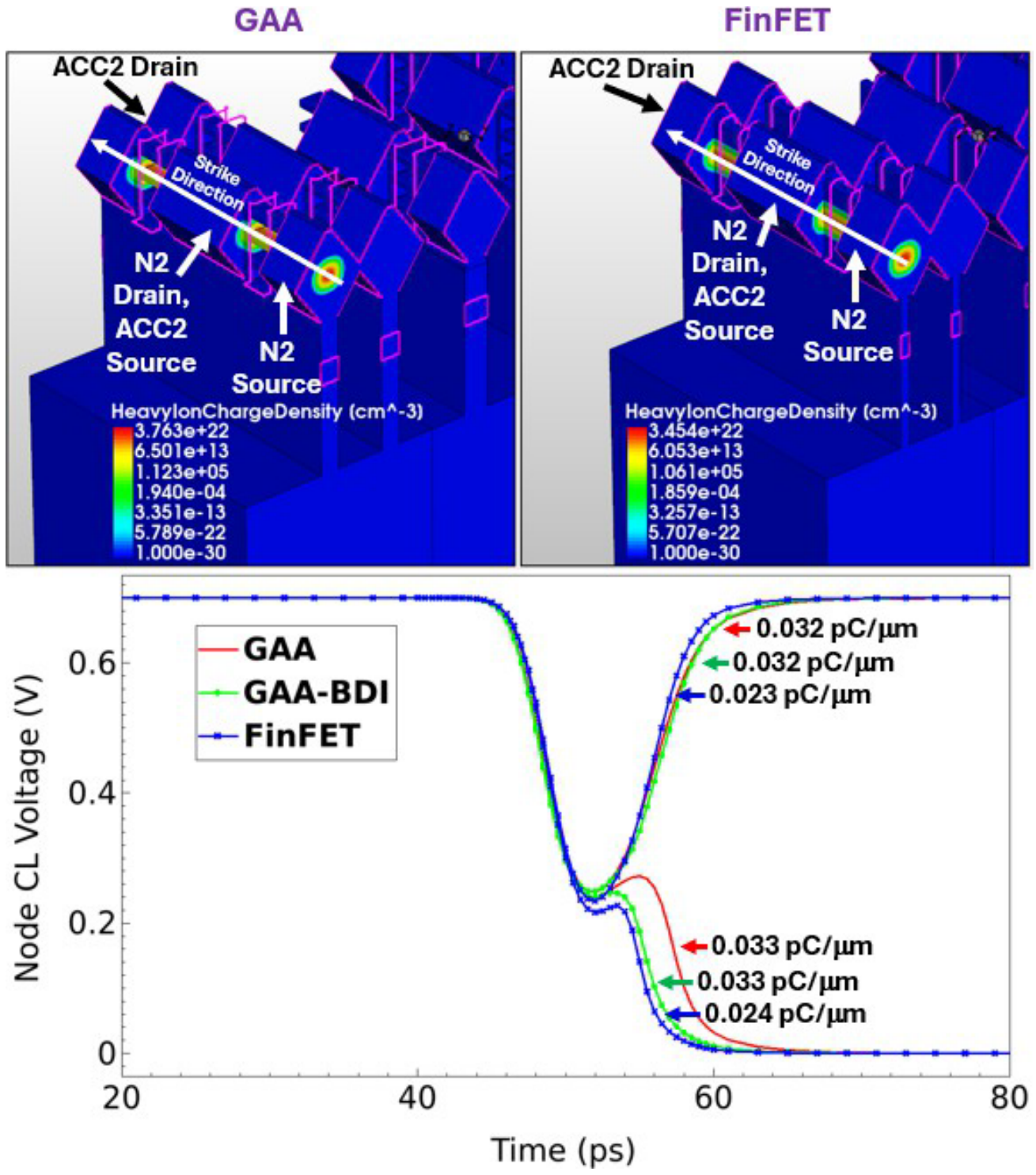

Fig. 8. Channel strike for 3 nm SRAMs. It goes through the middle sheet/fin from source to drain.

### *A. Channel Strike*

One of the critical strike positions is called the “channel strike”. This is a radiation strike along the middle sheet (or middle of the fin for FinFET) from source to drain. In this case, the pull-down transistor N2 is next to the access transistor ACC2. Therefore, the “channel strike” goes through both transistors and has the potential to turn them both on.

Fig. 8 shows the “channel strike” location on the top and a sweep of LET values on the bottom. The particle strike begins around 50 ps. Only the LET values close to where the node voltage is about to flip are shown.

From the results, it can be seen that the GAA and GAA-BDI flip at about the same LET value (0.032 pC/µm to 0.033 pC/µm). The GAA-BDI is simply the GAA with BDI. The strike is in the channel region, so it is not close to the substrate, and therefore it is not expected that the radiation strike will be different with BDI or not. The FinFET flips the earliest at about 0.024 pC/µm.

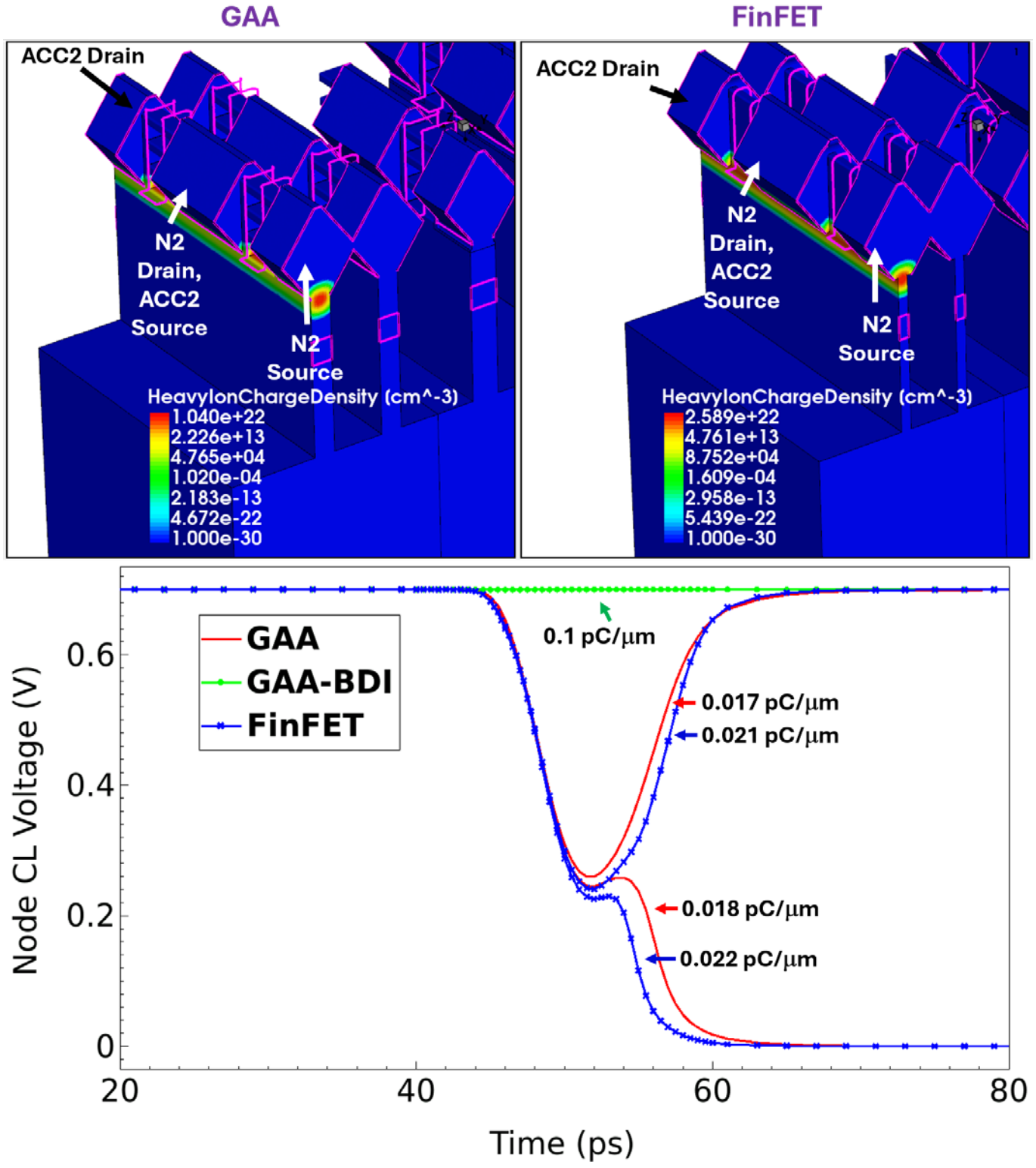

Fig. 9. Substrate strike (1.5 nm below epi) for 3 nm SRAMs. It strikes from source to drain.

Therefore, the GAA-FET SRAM is about 38.3% more radiation-hard compared to a FinFET SRAM for the channel strike. A possible reason is that GAA-FET has better electrostatic control in the channel than FinFET.

## *B. Substrate Strike (1.5 nm below epi)*

Another critical strike position is the “substrate strike”. It is positioned 1.5 nm below the source/drain epitaxy and goes from source to drain. Fig. 9 shows the location and the LET each device flips at. The GAA flips earlier at 0.018 pC/µm compared to the FinFET which flips at 0.022 pC/µm. However, the GAA-BDI does not flip even at 0.1 pC/µm. This is due to the oxide that is in the path of the strike. A possible reason for the FinFET being more radiation-hard than the GAA for this strike location is that the FinFET has a thinner middle substrate (the region between the top part that contains the sheets and “diamond” epi structure and the substrate that connects all the fins together). As a result, it is more resistant for the generated electron-hole pairs (EHPs) to travel to the storage node to flip the cell. This will be further studied and proved in Section IV-C and IV-E.

## *C. Substrate Strike (20 nm below epi)*

The FinFET for the substrate strike positioned 1.5 nm below the S/D epi was found to be more resilient than the GAA. The possible reason was that the FinFET has a thinner middle

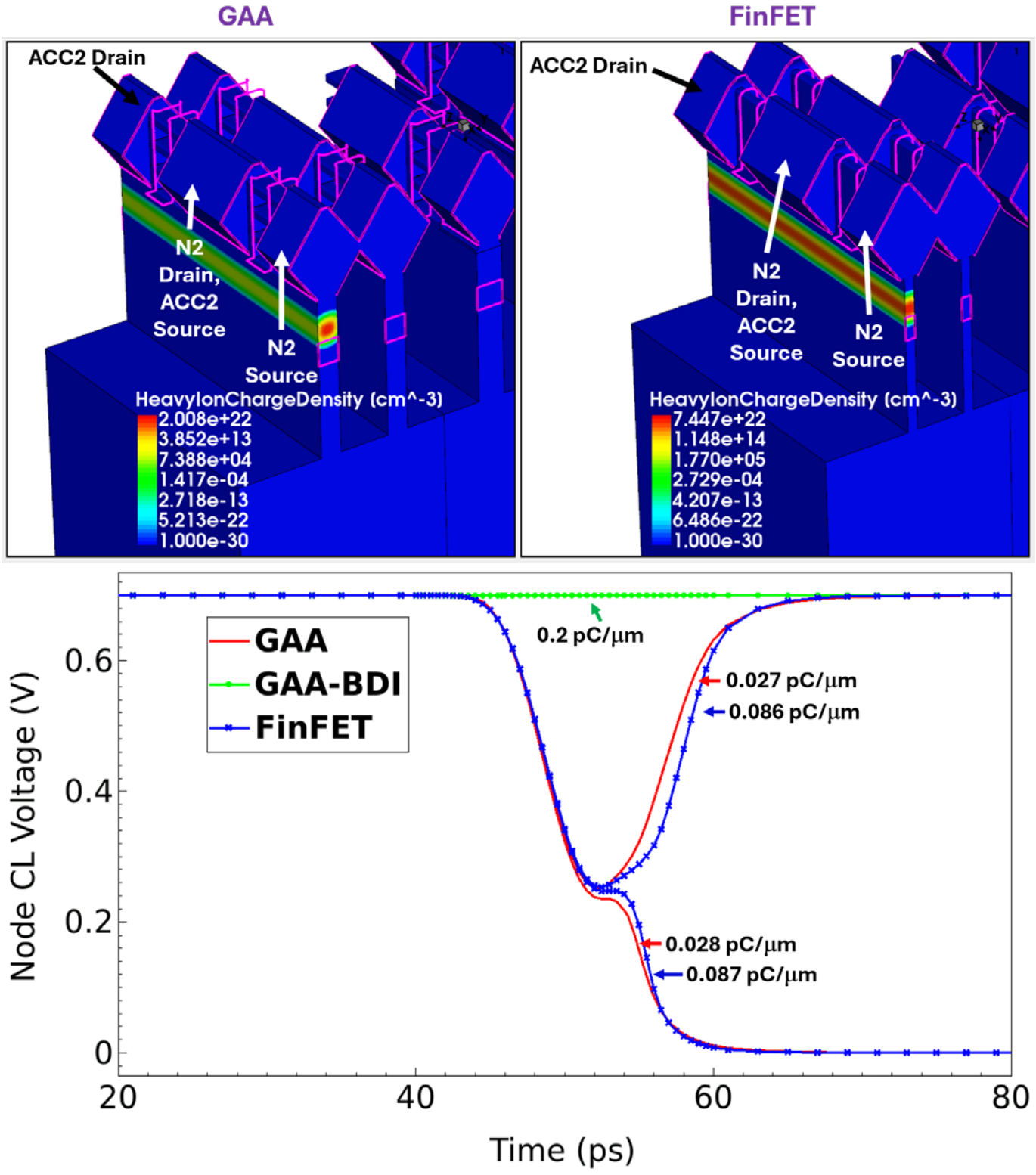

Fig. 10. Substrate strike (20 nm below epi) for 3 nm SRAMs. It strikes in the source to drain direction.

substrate. If the strike were positioned even lower into the middle substrate region, then it is expected that the FinFET

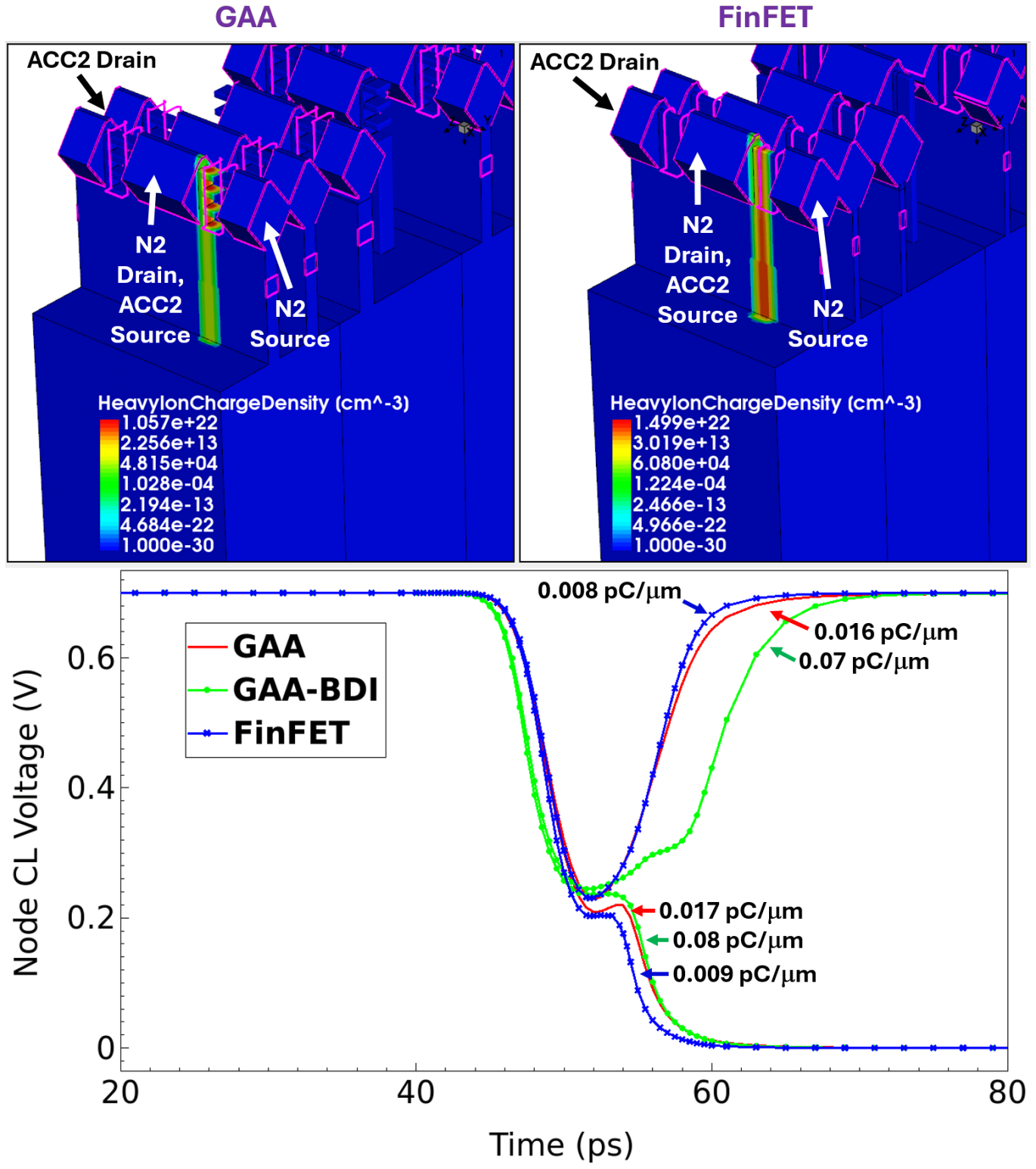

Fig. 11. Top strike (7 nm from drain N2) for 3 nm SRAMs. It goes through all the sheets/fin vertically.

would still be even more resilient than the GAA. Therefore, another substrate strike positioned 20 nm below the S/D epi was conducted. Fig. 10 shows the strike location and the LET that the devices flip at. The FinFET is now about 3x more resilient than the GAA in terms of LET. The GAA-BDI is still the most resilient even though the strike is not through the oxide because the BDI still isolates the substrate from the top part of the structure.

## *D. Top Strike (7 nm from drain N2)*

Another important strike location is the top strike. The top strike goes through all the sheets (or fin) from the top. In this case, the top strike is positioned 7 nm from the drain of N2. Fig. 11 shows the location and results. The GAA-BDI is the most radiation-hard in this case, where it flips from 0.07 pC/µm to 0.08 pC/µm. The GAA flips later than the FinFET, so the GAA is more radiation-hard. The reason for this difference is believed to be that the GAA does not fully have semiconductors only in its path because there is also the spacing between the sheets that does not allow significant EHP generation. Thus, the GAA-FET (both GAA and GAA-BDI) has a smaller sensitive volume compared to the FinFET in this case.

## *E. Diagonal Strike (from transistor N2 to P1)*

Another strike that was tested is called a “diagonal strike”. This strike goes from transistor N2 to P1 diagonally through the middle sheet/fin. Transistors N2 and P1 are initially off. If a strike hits both in the channel, it could turn both of them on momentarily and possibly flip the SRAM cell.

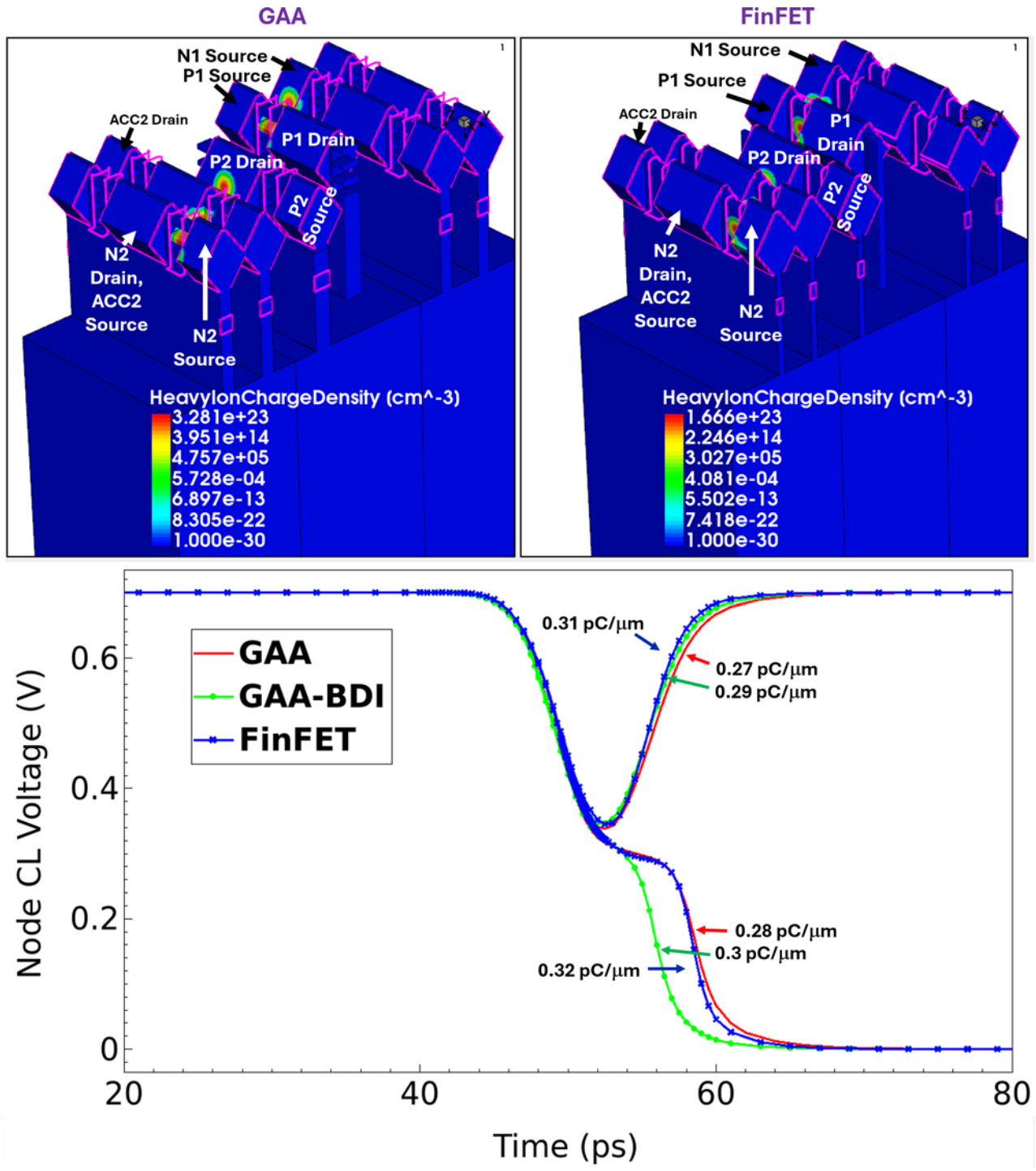

Fig. 12. Diagonal strike from transistor N2 to P1 for 3 nm SRAMs. It goes through the middle sheet or middle of the fin.

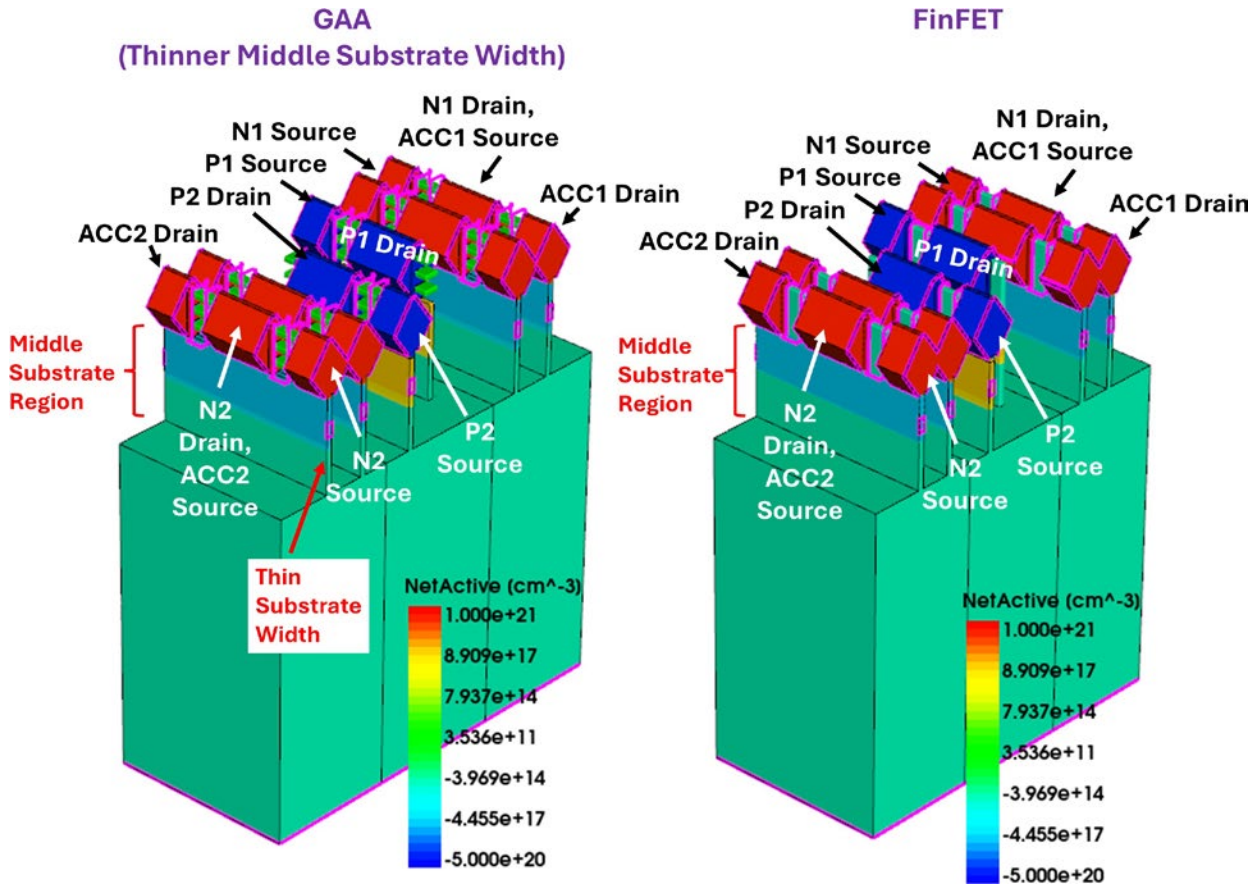

Fig. 13. Comparison of GAA with reduced middle substrate width and the FinFET.

Fig. 12 shows the location and results of the strike. The LET to flip the bit is much higher than the one from the channel strike. This is likely due to P1 being a pull-up transistor and being much weaker than N2 and ACC2. The FinFET also flips later than the GAA and the GAA-BDI. A reason for this is that the FinFET has a narrower fin width of 6 nm compared to GAA-FET (both GAA and GAA-BDI) that has a much wider sheet width of 13 nm for the NMOS and 17 nm for the PMOS. This means the FinFET has a smaller sensitive volume in this particular strike and so there is less semiconductor in its path.

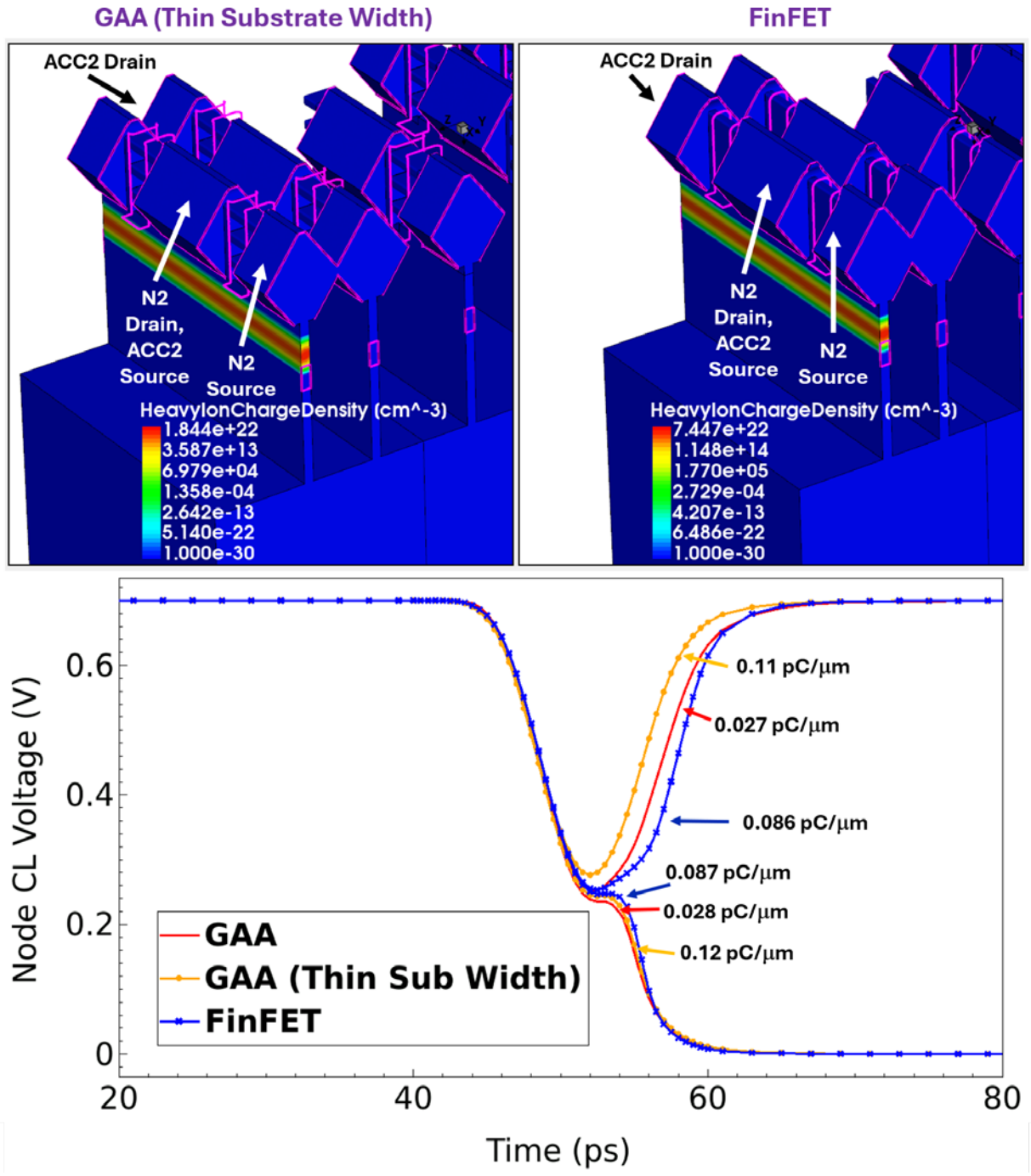

Fig. 14. Substrate strike (20 nm below epi) for the GAA, GAA with reduced middle substrate width, and FinFET. It strikes in the source to drain direction.

### *F. Study of the Middle Substrate Width*

For the substrate strikes in Section IV-B and IV-C, it was found that the FinFET was more radiation-hard than the GAA. It was suspected that the width of the “middle substrate” region was the reason. Fig. 13 shows the definition of the “middle substrate”. It is the region of the substrate that connects the top part and the main substrate. This part is generally the same as the sheet width (or fin width) due to how the structure was constructed.

In addition to the proof in Section IV-C, another way to prove that this middle substrate region is the reason for the difference in radiation hardness would be to reduce the GAA middle substrate width to match the FinFET. As stated previously, the middle substrate is generally the same width as the sheet/fin width. The GAA uses a 13 nm width for the NMOS and a 17 nm width for the PMOS. The FinFET uses a 6 nm width for the NMOS and PMOS. So, the GAA middle substrate width was reduced to 6 nm as well for both NMOS and PMOS to match the FinFET. Note that the channel sheet width is not changed, so the device is still unchanged in terms of $I_DV_G$ characteristics and the butterfly curves. Fig. 13 shows the new GAA SRAM structure.

Fig. 14 shows the LET that each device flips at with the substrate strike positioned 20 nm below the S/D epitaxy. The GAA-BDI is not shown. The GAA SRAM with the thinner middle substrate width now flips later than the regular GAA and the FinFET. Since the GAA has improved in radiation hardness with the thinner middle substrate width, this shows the significance of that region and that it is indeed the cause of the worse radiation hardness for the original GAA.

## V. Discussion

The LET that each device flips at for the different strikes is summarized in Table II and the percentage differences are summarized in Table III.

If comparing all three devices, the GAA-BDI is the most radiation-hard except for the diagonal strike, where it is still quite similar to the FinFET.

If only comparing between the GAA and the FinFET, then the radiation hardness depends more on the strike location. The FinFET was more radiation-hard in the substrate and diagonal strikes because of its thin fin and thin middle substrate width. The GAA used a larger sheet width that led to a thicker middle substrate width during structure creation. Otherwise, the GAA is more radiation-hard for the strikes that affect the channel region more, such as the channel strike and top strike. The reason for this is that GAA-FET has better electrostatic control within the channel than FinFET. However, this study shows that the GAA can be improved substantially by adding BDI to improve its radiation hardness to be even more radiation-hard than the FinFET in the substrate strikes. Additionally, more attention should be focused on investigating the use of a thin middle substrate width to further improve the radiation hardness of devices.

TABLE II
Flipping LET of the 3 nm Devices.

| **Strike Location** | **LET it flips at (pC/$\mu$m)** | | |
| --- | --- | --- | --- |
| | **GAA** | **GAA-BDI** | **FinFET** |
| **Channel Strike (From Source N2 to Drain ACC2, Through Middle Sheet/Fin)** | 0.032 - 0.033 | 0.032 - 0.033 | 0.023 - 0.024 |
| **Substrate Strike (From Source N2 to Drain ACC2, 1.5 nm below epi)** | 0.017 - 0.018 | > 0.1 | 0.021 - 0.022 |
| **Substrate Strike (From Source N2 to Drain ACC2, 20 nm below epi)** | 0.027 - 0.028 | > 0.2 | 0.086 - 0.087 |
| **Top Strike (Through All Sheets/Fin, 7 nm from drain N2)** | 0.016 - 0.017 | 0.07 - 0.08 | 0.008 - 0.009 |
| **Diagonal Strike (Transistor N2 to P1, Through Middle Sheet/Fin)** | 0.27 - 0.28 | 0.29 - 0.3 | 0.31 - 0.32 |

TABLE III
Flipping LET Percentage Difference Between "GAA" and "FinFET".

| **Strike Location** | **Approximate % Difference in LET (using average)** |
| --- | --- |
| **Channel Strike (From Source N2 to Drain ACC2, Through Middle Sheet/Fin)** | GAA is 38.3% more than FinFET |
| **Substrate Strike (From Source N2 to Drain ACC2, 1.5 nm below epi)** | FinFET is 22.9% more than GAA |
| **Substrate Strike (From Source N2 to Drain ACC2, 20 nm below epi)** | FinFET is 214.5% more than GAA |
| **Top Strike (Through All Sheets/Fin, 7 nm from drain N2)** | GAA is 94.1% more than FinFET |
| **Diagonal Strike (Transistor N2 to P1, Through Middle Sheet/Fin)** | FinFET is 14.5% more than GAA |

## VI. Conclusion

This work discussed the radiation hardness of 3 nm FinFET and 3 nm GAA-FET 6T-SRAM bit cells. A 3 nm GAA-FET without BDI (GAA), a 3 nm GAA-FET with BDI (GAA-BDI), and a 3 nm FinFET without BDI (FinFET) were created. Various strikes were conducted in several key locations that the SRAMs were most vulnerable to. It was found that the GAA-BDI was the most radiation-hard device in the strikes conducted, except for the diagonal strike. The GAA and FinFET were harder to determine on which was more radiation-hard. The GAA was more radiation-hard for strikes within the channel region. The FinFET performed better in substrate strikes and diagonal strikes because the middle substrate width and fin width were smaller than in the GAA. This work emphasizes that the way the structure is created and the dimensions used are both important to the radiation hardness of devices.

## Acknowledgment

Sandia National Laboratories is a multimission laboratory managed and operated by National Technology Engineering Solutions of Sandia, LLC, a wholly owned subsidiary of Honeywell International Inc., for the U.S. Department of Energy’s National Nuclear Security Administration under contract DE-NA0003525.